\documentclass[conference]{IEEEtran}
\IEEEoverridecommandlockouts
\usepackage{cite}
\usepackage{amsmath,amssymb,amsfonts}
\usepackage{algorithmic}
\usepackage{graphicx}
\usepackage{textcomp}
\usepackage{xcolor}
\usepackage{float}
\usepackage{placeins}
\def\BibTeX{{\rm B\kern-.05em{\sc i\kern-.025em b}\kern-.08em
    T\kern-.1667em\lower.7ex\hbox{E}\kern-.125emX}}
\begin{document}

\title{EduRAG: A Retrieval-Augmented Chatbot for Open Educational Resource Discovery\\
% \thanks{This work was supported by the School of Emerging Technologies (SET), Towson University, under a grant for the Open Textbook Discovery Chatbot Project (Summer 2024–Summer 2026).}
}

\author{
\IEEEauthorblockN{
Tayyab Ali\IEEEauthorrefmark{1},
Sowmya Sathi\IEEEauthorrefmark{1},
Shivani Samarla\IEEEauthorrefmark{1},
Hong Li\IEEEauthorrefmark{3},
Xiaocan Lucy Wang\IEEEauthorrefmark{2},
Bill Helman\IEEEauthorrefmark{3},
Rick Davis\IEEEauthorrefmark{3},\\
Xin Huang\IEEEauthorrefmark{1}
}
\IEEEauthorblockA{\IEEEauthorrefmark{1}
\textit{Department of Computer and Information Sciences, Towson University}\\
Towson, USA
}
\IEEEauthorblockA{\IEEEauthorrefmark{2}
\textit{Brown University Library}\\
Brown University, USA
}
\IEEEauthorblockA{\IEEEauthorrefmark{3}
\textit{Albert S. Cook Library, Towson University}\\
Towson, USA
}
}
\maketitle

\begin{abstract}
The increasing accessibility of open educational resources (OER) has posed new obstacles for the efficient identification of pertinent learning materials due to the fragmented nature of digital repositories. Based on a grant-supported research project at Towson University, this article presents EduRAG, a research-driven chatbot built on Retrieval-Augmented Generation (RAG), designed to enhance access to open textbooks and educational materials. Unlike standard generative models, this open textbook chatbot combines semantic retrieval with large language model (LLM) development to deliver contextually relevant, grounded responses to academic inquiries.
To ensure technical transparency and reproducibility, metadata for 15,225 textbooks was gathered from various OER repositories, including the Open Textbook Library, OASIS, and MERLOT, and subsequently indexed utilizing a FAISS vector database with sentence-transformer embeddings. The open textbook chatbot employs a locally hosted Llama 3.1 model to produce replies derived from acquired contextual information, mitigating the risk of AI hallucinations. The experimental assessment of relevant academic queries yielded an average response delay of 7.85 seconds and semantic similarity score of 0.56. The model was adapted by following the librarian-curated reference service standards. The findings demonstrate that this method significantly enhances the accessibility and discoverability of open textbooks via structured conversational engagement, providing a proof of concept of a scalable framework for intelligent educational assistants and AI-powered library reference support.
\end{abstract}


\section{Background}
Textbook affordability remains a persistent financial challenge for degree-seeking students in higher education. At Towson University (TU), full-time undergraduate students spend approximately \$960 per year on books and supplies, according to the 2024-2025 Common Data Set \cite{towson_cds_2025}. Open textbooks, a key category of Open Educational Resources (OER), offer a promising solution for reducing these costs. However, despite growing awareness, adoption remains uneven because open textbooks are dispersed across numerous platforms and repositories, making discovery difficult and time-consuming for both faculty and students.

To address this challenge, an interdisciplinary, cross-institutional team including four librarians and one Computer Science (CS) faculty member from TU and Brown University launched a grant-funded project in 2024 to develop EduRAG, an open textbook discovery chatbot. Funded by the School of Emerging Technologies (SET) from 2024 through 2026 \cite{towson_set_2026}, the project aims to improve access by integrating an intelligent chatbot into the TU library website. Designed to deliver an interactive, conversational, and data-driven search experience powered by AI, the chatbot enables users to efficiently identify relevant open textbooks while advancing institutional efforts to reduce course material costs and promote open education.

Over the past year, the SET grant team has developed the chatbot through multiple iterative phases. These phases included harvesting and cleaning metadata from three major OER platforms (Open Textbook Library, MERLOT, and OASIS), implementing a Retrieval-Augmented Generation (RAG) framework to enhance response accuracy, and conducting extensive fine-tuning of large language models (LLMs) in a local environment. By leveraging emerging technologies such as machine learning, natural language processing (NLP), LLMs, and conversational flow modeling, the chatbot guides users through a textbook discovery process that simulates a reference-style interaction.

\section{Introduction}
Advanced technologies that enable efficient and effective access are necessary as the abundance of online resources increases the effects of the digital transformation on the educational sector \cite{smith2021digital}. In response, the SET grant team envisions a cutting-edge solution: a chatbot designed to facilitate the efficient discovery and use of open educational resources by instructors and students. While standard LLM implementations often suffer from "hallucinations" or outdated knowledge, the EduRAG framework utilizes a Retrieval-Augmented Generation (RAG) process driven by the Llama 3.1 model  \cite{lewis2020rag,gao2024rag,touvron2024llama3}, enabling educational applications to engage in human-like dialogues and perform complicated language processing \cite{brown2020education}. This approach integrates open textbook metadata with generative capabilities to provide contextually enhanced, tailored interactions, significantly enhancing the chatbot’s effectiveness \cite{taylor2021chatbots}. Unlike “vanilla” LLMs, the EduRAG chatbot refines the inquiry process to address the specific academic needs of users seeking teaching and learning materials. It further supports individualized learning by not only responding to targeted questions about textbook content but also dynamically adapting to users’ interaction histories \cite{nguyen2022adaptive}.

In addition, the EduRAG chatbot extends beyond a conventional engineering implementation by optimizing the RAG pipeline for fragmented OER metadata. It employs a recursive character-based text splitter (chunk size: 1,000; overlap: 100) and the sentence transfer embedding model \cite{reimers2019sentencebert, wang2020minilm} to index 15,225 unique records from three OER platforms. Furthermore, to ensure ethical data provenance and legal compliance, the data collection process was restricted to publicly accessible metadata, adhering strictly to the protocols and terms of service of the Open Textbook Library, OASIS, and MERLOT.

By leveraging machine learning, natural language processing (NLP), and conversational flow modeling, the EduRAG chatbot not only supports personalized learning experiences but also draws on users’ interaction histories to generate tailored recommendations, rather than simply responding to queries. This reflects the SET grant project’s overarching objective and demonstrates how AI can transform information seeking in higher education while laying the groundwork for future intelligent educational assistants. As AI continues to evolve, the SET grant team plans to expand EduRAG’s capabilities by incorporating multilingual support and full-text indexing to improve output precision \cite{langchain2023,chainlit2025}. These future developments will strengthen the chatbot’s role as a vital educational tool by broadening its impact and ensuring its continued relevance in a rapidly changing technological landscape \cite{zhao2023ai}.

\begin{figure}[t]
\centering
\includegraphics[width=\columnwidth]{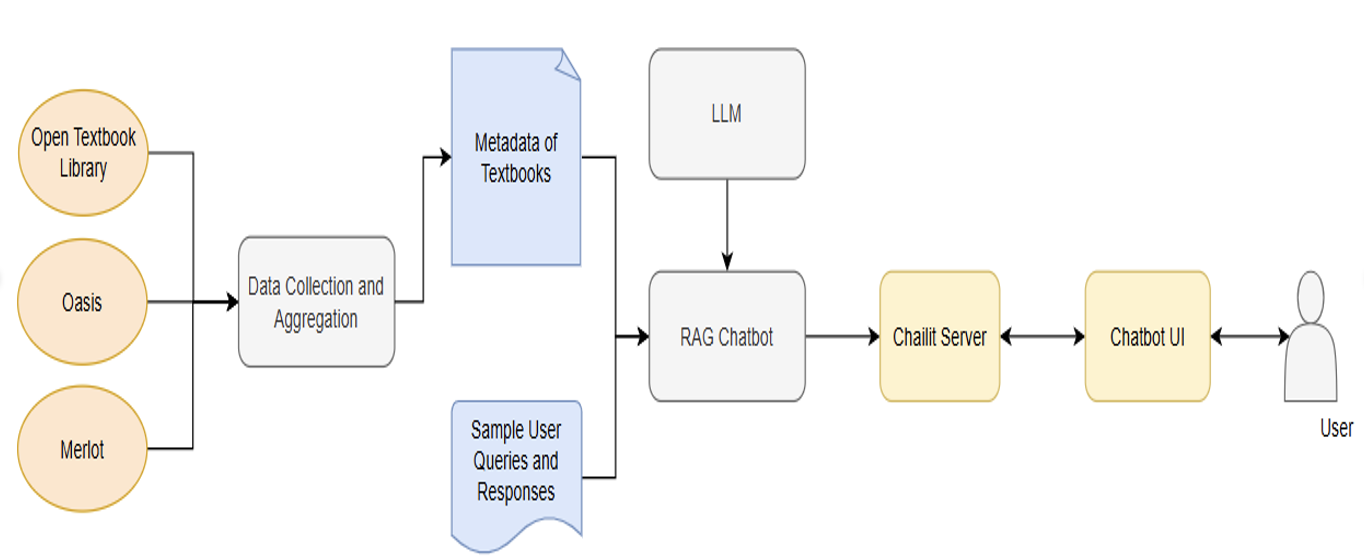}
\caption{System Overview of the Proposed EduRAG Chatbot for OER Discovery}
\label{fig:sys_overview}
\end{figure}

The EduRAG chatbot is a domain-specific RAG framework tailored for open educational resource (OER) discovery. the design of a unified semantic retrieval pipeline that integrates fragmented OER metadata from multiple repositories into a single searchable index and the development of a structured, prompt-guided generation strategy aligned with library reference standards to ensure consistent and grounded responses. A comparative evaluation of multiple locally hosted large language models, analyzing the trade-offs between response latency and semantic alignment in an academic discovery setting. These contributions demonstrate how RAG-based systems can be adapted to domain-specific educational applications beyond generic implementations. Fig.~\ref{fig:sys_overview} illustrates the overall architecture of the EduRAG system, highlighting the interaction between data ingestion, vector indexing, semantic retrieval, and response generation. This pipeline enables the system to transform fragmented OER metadata into a unified conversational interface.

\section{Related Work}
The evolution of Natural Language Processing (NLP) in educational technology has transitioned from simple keyword-based indexing to sophisticated conversational agents. This section contextualizes EduRAG within the broader landscape of Large Language Models (LLMs) and Retrieval-Augmented Generation (RAG), addressing the "engineering-to-research" gap by highlighting domain-specific optimizations for OER discovery.

\subsection{Large Language Models in Educational Chatbots}
The ability of LLMs to produce language that resembles human interaction has had a significant transformative impact on the design and concept of the EduRAG chatbot. With AI's ability to provide sophisticated interactions previously impossible, groundbreaking models like Llama 3.1 \cite{touvron2024llama3} have raised the bar for natural language creation and understanding \cite{brown2020fewshot}. These models improve educational chatbots by giving precise, thorough, and contextually appropriate answers, which makes the chatbot useful in academic library environments where complicated queries are asked. In addition, as noted by industry trends, the ethical incorporation of these technologies is essential to guaranteeing their beneficial contributions to learning environments, promoting equity and inclusivity for learning materials and textbook affordability \cite{bender2021stochastic, lewis2020rag}.

\subsection{Retrieval-Augmented Generation (RAG)}
A revolutionary development in chatbot technology is Retrieval-Augmented Generation (RAG), which addresses the "hallucination" problem inherent in standard LLMs by grounding output in external data. The RAG framework enables chatbots to quickly retrieve data from large databases by combining LLM generative capabilities with robust information retrieval (IR) systems. In educational and academic library contexts, where users require precise and targeted answers, this functionality is especially helpful. 

RAG-enabled chatbots can deliver highly relevant, up-to-date, and context-aware information by dynamically drawing on diverse knowledge sources. As a result, responses are more comprehensive and immediately useful to users \cite{lewis2020rag}. This approach streamlines the learning process and enhances overall educational efficiency by reducing the time and effort needed to locate reliable academic resources. Moreover, by producing responses that are both factually accurate and contextually nuanced, RAG systems improve user experience and foster deeper understanding and engagement with the content \cite{komeili2021question}.

Although standard RAG patterns are well established, the EduRAG chatbot distinguishes itself through its orchestration of multi-repository OER metadata (OASIS, MERLOT, OTL) into a unified semantic index. By dynamically referencing this integrated knowledge base, the chatbot ensures accurate, context-rich responses that further enhance user experience and encourage deeper interaction with educational materials.
\subsection{Fine-Tuning Techniques for Domain-Specific Adaptation}
LMs can be specifically tailored to the complexities of instructional subjects through fine-tuning, increasing efficacy in classroom environments. These models can be trained on education-related datasets to match student demands and pedagogical requirements \cite{howard2018ulmfit}. In order to provide support that is both academically sound and pedagogically suitable, specialization is required \cite{mcroberts2021finetuning}. While the newest references from 2024 highlight the rise of "Agentic RAG" \cite{langchain2023}, the EduRAG chatbot focuses on a robust, locally hosted baseline to ensure data privacy and zero-latency performance in university settings.

\subsection{Integrating LLMs with Educational Databases}
Integrating LLMs with educational databases involves resolving data privacy and security issues while ensuring smooth communication between various technologies. This integration enables chatbots to provide more focused educational support and encourages the creation of tailored learning experiences \cite{mcroberts2021finetuning}. Furthermore, hybrid models that integrate LLMs with machine learning classifiers, as implemented via the sentence-transformers architecture \cite{reimers2019sentencebert}, improve the capacity to offer precise and tailored recommendations. By grounding the Llama 3.1 model in curated OER metadata from the Open Textbook Library, OASIS, and MERLOT, the EduRAG chatbot addresses the fragmentation of open educational resources, providing a foundation for future developments in intelligent educational assistants.

% \begin{figure*}[t]
% \centering
% \includegraphics[width=\textwidth]{p1.png}
% \caption{RAG Query Processing Flow - How user queries are embedded, matched against the vector database, and augmented for LLM response generation}
% \label{fig:two_stage_unet}
% \end{figure*}

\section{Method}
\begin{figure}[t]
\centering
\includegraphics[width=\columnwidth]{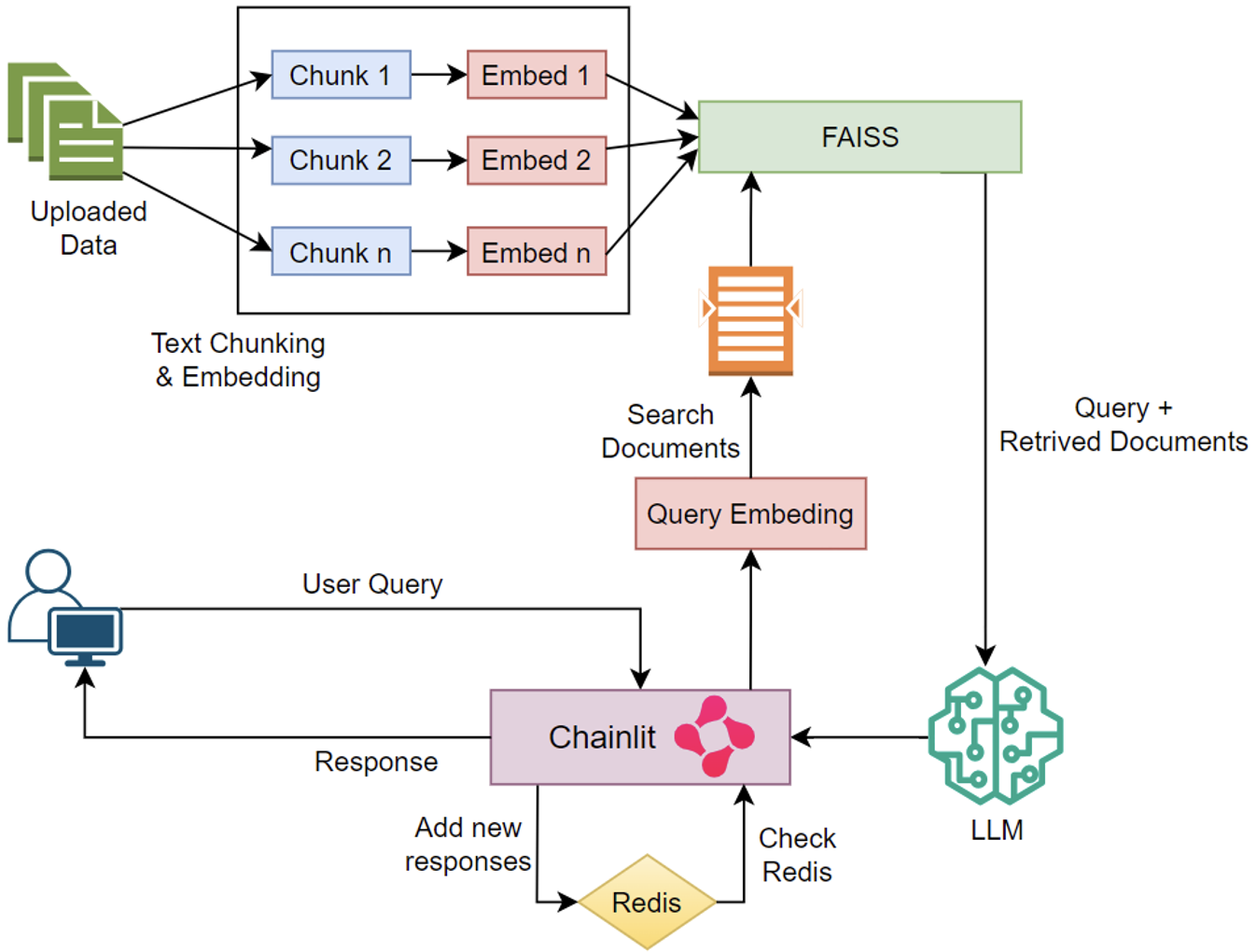}
\caption{Architecture of the Proposed RAG-Based OER Discovery System}
\label{fig:sys_archi}
\end{figure}

The EduRAG framework is designed to move beyond a conventional engineering implementation by optimizing the RAG pipeline \cite{gao2024rag} to address the structural complexities of fragmented OER metadata by using ollama \cite{ollama2024}. Its system architecture comprises four primary stages: data acquisition, vector indexing, semantic retrieval, and grounded response generation. Fig.~\ref{fig:sys_archi} illustrates details, including data ingestion, preprocessing, vector storage, retrieval, and response generation.

\begin{figure*}[t]
\centering
\includegraphics[width=\textwidth]{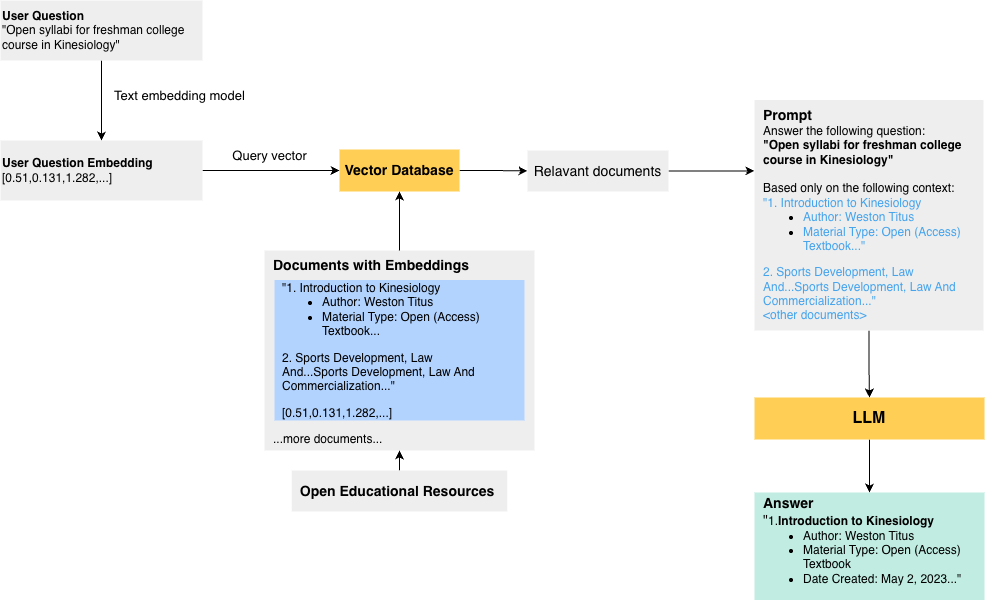}
\caption{Query Processing Pipeline in the RAG-Based Chatbot}
\label{fig:query_pipeline}
\end{figure*}
\subsection{Data Collection and Ethical Compliance}
Textbook metadata was harvested from three prominent OER repositories: OASIS, the Open Textbook Library, and MERLOT \cite{oasis,opentextbooklibrary,merlot}. These sources were selected for their broad coverage of openly accessible educational materials across diverse academic disciplines. The data collection involves the following: 
automatically extract textbook information 
\begin{itemize}
\item Scraping Technique: The metadata of open textbooks (e.g., authors, title, and subjects) through the three platforms needs to be harvested and ingested to EduRAG. Custom scripts were developed using the BeautifulSoup library \cite{beautifulsoup} to parse HTML content. Web pages were retrieved via HTTP requests, and relevant metadata fields were extracted using HTML class selectors.
\item Asynchronous Processing: To improve efficiency and manage rate limiting, an asynchronous approach using aiohttp \cite{aiohttp} and asyncio \cite{python_asyncio} was implemented. Pagination-based crawling enabled traversal of all available result pages across the OER platforms, while additional textbook detail pages were accessed to extract richer metadata, including full descriptions, publication dates, licensing information, subject categories, and direct resource links.
\item Ethical Data Provenance: To ensure ethical data provenance and legal compliance, the data collection process through the three open textbook platforms was strictly limited to publicly accessible metadata. The scraping scripts were configured to respect the protocols of each repository, ensuring adherence to the terms of service of the participating institutions.
\item Data Integration: Since the three datasets used different data schemas, the team preprocessed the crawled raw metadata and aligned fields that may be named differently at the three platforms into a relatively consistent structure. Records with missing essential metadata were filtered. Preprocessing aligned disparate schemas into a consistent structure, removing duplicates via title-author matching to ensure a clean dataset of 1,528 textbooks from OTL, 3,039 from OASIS, and 9,836 from MERLOT.
\end{itemize}

\subsection{Document Construction and Vector Indexing} 
Cleaned open textbook metadata was converted into document objects for semantic indexing. To ensure technical transparency and reproducibility, the following parameters were utilized:
\begin{itemize}
\item Text Splitting: Document objects were divided using a recursive character-based text splitter with a chunk size of 1,000 characters and a 100-character overlap. This specific configuration was chosen to maintain the semantic integrity of detailed information about resources which often exceed standard sentence lengths.
\item Embedding Model: Chunks were embedded into dense vectors using the sentence transfer embedding model \cite{reimers2019sentencebert}. This model provides an optimal balance between retrieval latency and semantic accuracy for educational queries \cite{wang2020minilm}.
\item Vector Database: Embeddings were stored in a Facebook AI Similarity Search index (FAISS). FAISS enables high-speed similarity searches through L2 (Euclidean distance) metrics, essential for the real-time conversational discovery required in a library setting \cite{johnson2019faiss}.

\end{itemize}

\subsection{Semantic Retrieval and Grounded Generation}
After the vector database was established, when a user submits a query through the Chainlit interface \cite{chainlit2025}, the EduRAG system performs a similarity search to retrieve from the vector database the top k=8 most relevant chunks that will generate the most relevant open textbooks the user queried.
\begin{itemize}
    \item Retrieval Rationale: A higher k value (k=8) was selected compared to standard RAG implementations (k=3-5) to accommodate the diversity of OER repositories and ensure that a multi-disciplinary range of textbooks is presented to the user.
    \item Grounded Generation: These chunks form the context for response generation using locally hosted large language models (LLMs) managed through the Ollama framework \cite{ollama2024}. Specifically, models such as LLaMA 3.1 \cite{touvron2024llama3}, LLaMA 4 \cite{llama4}, Mistral~\cite{jiang2023mistral}, Gemma~\cite{gemma2024}, Qwen~\cite{bai2023qwen}, and Phi~\cite{gunasekar2023phi} were evaluated to analyze trade-offs between latency and semantic alignment. By grounding the model in retrieved metadata, the system mitigates "hallucinations" common in vanilla LLMs. A structured prompt template guides the model to produce concise, factual textbook recommendations while adhering to defined output constraints. This prompt-driven approach enhances the quality and consistency of responses, ensuring that users receive accurate and reliable information. Fig.~\ref{fig:query_pipeline} illustrates the query processing workflow, in which user queries are embedded, matched against the FAISS vector store, and used to augment the language model’s responses.
\end{itemize}

\subsection{User Interface and Caching}
The chatbot interface was implemented in Chainlit \cite{chainlit2025} to support real-time user interaction and token-level response streaming. Behind the scene, the team used Redis as a storage layer to increase response efficiency for repeated queries \cite{redis2024}. When the user makes an open textbook query over the chatbot interface, and if the query was previously processed by EduRAG, the cached response generated from Redis  would be returned immediately without repeating the result generation and retrieval. This caching approach significantly reduces response latency and improved overall usability, in comparison with the chatbot response performance without the Redis layer.

\subsection{Evaluation metrics}
EduRAG was evaluated using fully system-generated performance metrics derived from batch benchmarking over 100 textbook-discovery queries. For each query, the system retrieved the top 8 documents from the FAISS vector index and then generated a response using a locally hosted Ollama model. In response to the call for more rigorous evaluation, the system's performance was measured via Latency and semantic similarity  score.
\begin{itemize}
    \item Latency evaluate the time required for the EduRAG system to generate a response after receiving a user query. In a RAG-based system, response time includes both the retrieval of relevant documents from the open textbook vector database and the generation of responses by the LLM language model the team has trained for the project. The latency is calculated as:

    \begin{equation}
    Latency = t_{end} - t_{start}
    \end{equation}

    where:
    
    $t_{start}$ represents the timestamp when the user query is received by the system and
    
    $t_{end}$ represents the timestamp when the generated response is returned to the user.
    
   Faster response times improve user satisfaction in real-time interactions where users gain quicker access to relevant learning resources. Low latency is essential for ensuring a smooth user experience in the systems.

    \item Semantic Similarity Score as a lightweight system-generated proxy for semantic alignment. For each query, a reference text was generated using GPT-2, and cosine similarity was computed between the sentence embedding of the EduRAG response and the sentence embedding of the GPT-2 reference, using the sentence transfer embedding model \cite{reimers2019sentencebert}. It evaluates the logical consistency and readability of the generated responses against user queries. It measures how effectively the model combines retrieved contextual information with generated text to produce a clear and meaningful response. The semantic score can be estimated using a similarity function between the generated response and a reference. This score is defined as:
    
    \begin{equation}
    SemanticSimilarity = cos(E(R_{gen}), E(R_{ref}))
    \end{equation}

    where:
    
    $R_{gen}$ is the generated EduRAG response
    
    $R_{ref}$ is the GPT-2-generated reference text for the same query.
    
    The $E(\cdot)$ denotes the sentence embedding function. Because this metric compares the response against another generated reference rather than a human-validated gold answer, it should be interpreted as a semantic-alignment proxy rather than as a direct measure of factual correctness, answer quality, or coherence. 
    
    A higher semantic score shows that the generated response from EduRAG is logically structured and contextually relevant to the user query. It is very important to maintain high coherence is in RAG systems, where retrieved information must integrated with generated language to ensure that responses remain understandable and useful to users.
\end{itemize}

\section{Results and Evaluation}
The research team evaluated the performance of the EduRAG chatbot for open textbooks through a pilot study involving over 150 diverse academic queries across disciplines such as environmental science, art history, nursing, and organic chemistry. These chatbot results serve as a foundational proof-of-concept for grounding Llama 3.1 in open textbook metadata and incorporating RAG in open educational resource discovery systems. The chatbot performance evaluation focused on the following aspects:
\subsection{Performance and Comparative Analysis}
We evaluated five locally hosted Ollama models, gemma2, llama3.1, llama4, mistral, and phi4, on a benchmark of 100 textbook-discovery queries. Across all evaluated models, FAISS retrieval latency remained very low, ranging from 0.014 s to 0.027 s, indicating that vector retrieval contributed minimally to end-to-end delay. Instead, total response time was dominated by language-model generation latency. Among the tested models, Llama 3.1 achieved the lowest average total latency at 7.855 s, followed by Gemma 2 at 8.377 s and Mistral at 10.500 s. Phi 4 and Llama 4 were slower, with average total latencies of 16.690 s and 19.847 s, respectively.

\begin{figure}[t]
\centering
\includegraphics[width=\columnwidth]{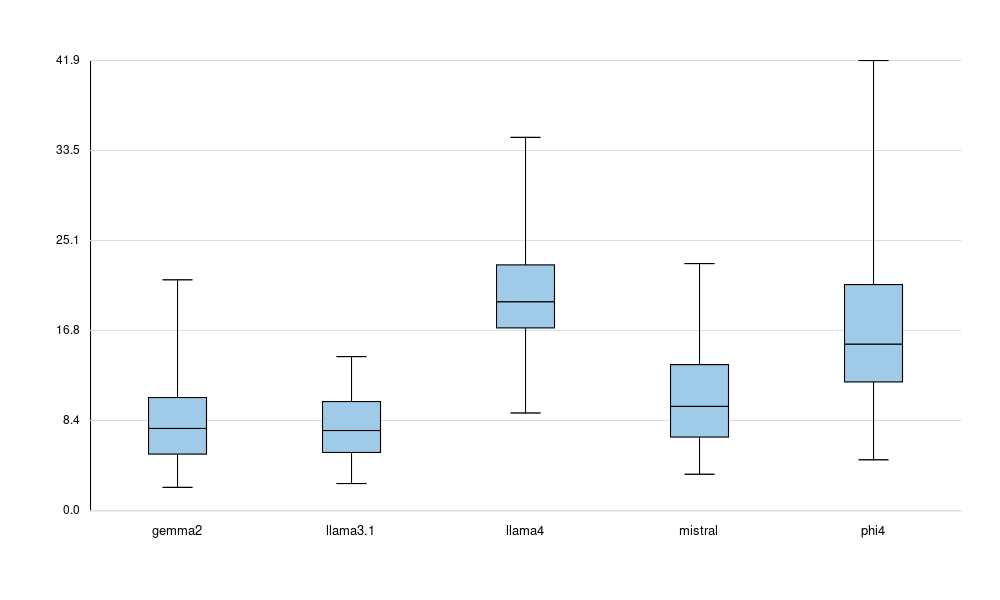}
\caption{Latency distribution across 100 benchmark queries for five Ollama models in the EduRAG system}
\label{fig:model_latency}
\end{figure}

As shown in Fig.~\ref{fig:model_latency} the latency distribution across the benchmark queries that llama3.1 and gemma2 not only achieved the lowest average latency, but also maintained more consistent response times than the slower models. In contrast, llama4 and phi4 exhibited substantially higher response-time distributions, indicating a greater computational cost for interactive use.

\begin{figure}[t]
\centering
\includegraphics[width=\columnwidth]{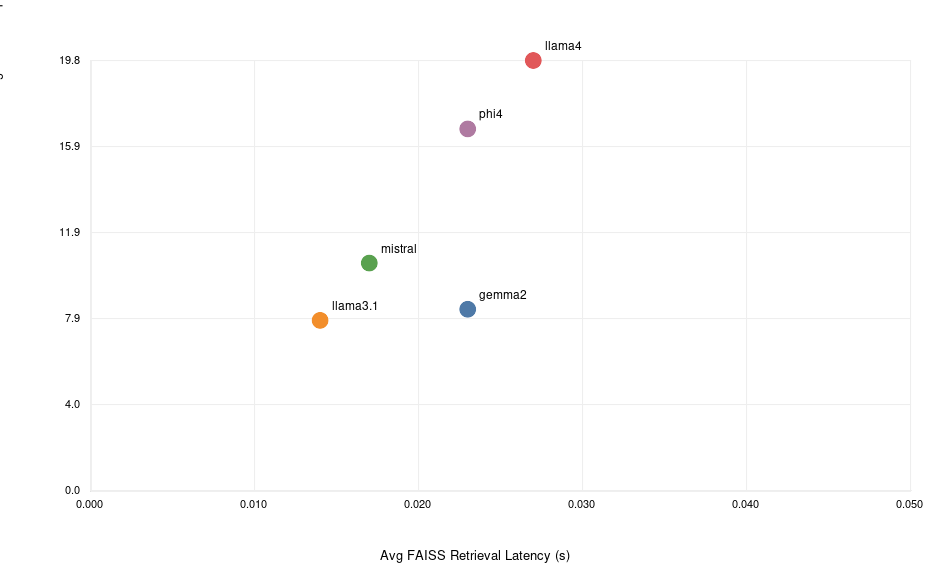}
\caption{Average FAISS retrieval latency versus average model response latency across evaluated models.}
\label{fig:retrival_vs_model}
\end{figure}

\begin{figure}[t]
\centering
\includegraphics[width=\columnwidth]{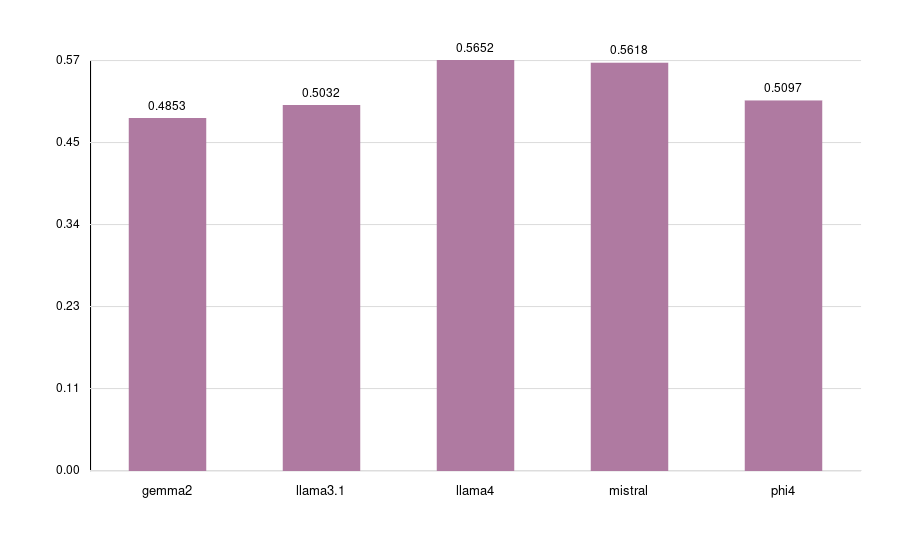}
\caption{Average semantic similarity score across evaluated Ollama models.}
\label{fig:semantic_score}
\end{figure}

Fig.~\ref{fig:retrival_vs_model} shows the relationship between FAISS retrieval latency and model response latency. All models cluster near zero on the retrieval-latency axis, while differing substantially on the model-response axis. This confirms that performance differences in the RAG pipeline are driven primarily by the generative model rather than the retrieval component.

Fig.~\ref{fig:semantic_score} compares the average semantic similarity proxy score across the five models. Under this system-generated metric, Llama4 obtained the highest average score (0.5652), followed closely by Mistral (0.5618). phi4 and Llama 3.1 achieved intermediate values of 0.5097 and 0.5032, while Gemma 2 produced the lowest score at 0.4853. Because this metric is computed as cosine similarity between the generated response and a GPT-2-generated reference for the same query, it should be interpreted as a lightweight semantic-alignment proxy rather than a direct measure of factual correctness or human-judged quality.

These results suggest that Llama 3.1 offers the best latency-performance tradeoff for interactive OER discovery, while Llama 4 and Mistral provide somewhat stronger semantic-alignment proxy scores at the cost of substantially slower responses. Gemma2 is also competitive from an efficiency standpoint, especially when shorter and faster responses are preferred.

\subsection{Comparative Analysis}
In internal testing, a "vanilla" Llama 4 model (without RAG augmentation) frequently failed to identify specific OER titles from the OASIS or MERLOT repositories, often hallucinating non-existent URLs. By contrast, the EduRAG framework successfully restricted the model’s output to the 15,225 verified records indexed in the FAISS store, demonstrating a clear qualitative advantage in "Discovery Accuracy" over standard generative approaches.  Although Llama4 achieved the highest semantic similarity proxy score, Llama3.1 was selected as the deployed model because it provided the best latency-performance tradeoff for interactive OER discovery. In a library-facing chatbot setting, response speed is essential for usability, and Llama 3.1 substantially reduced average end-to-end latency while still maintaining competitive semantic-alignment performance.  Overall, the results toward user queries show that the proposed EduRAG system can provide relevant educational resource recommendations with efficient response times and acceptable semantic scores.
\subsection{Technical Challenges and System Outcomes}
The EduRAG implementation for the open textbook chatbot highlighted several engineering bottlenecks:
\begin{itemize}
    \item Resource Management: Managing large LLMs via the Ollama framework required substantial computational resources for multi-gigabyte files.
    \item Adaptation: Rapid advancements in AI frameworks and technologies that are used for chatbot development, such as those documented in the LangChain repository, required continuous adaptation to maintain compatibility with the sentence-transformers embedding architecture.
    \item System Bottlenecks: Careful tuning of the recursive character-based text splitter (chunk size: 1,000; overlap: 100) was necessary to balance the granularity of the search with the LLM's context window limits.
\end{itemize}

Despite these technological challenges, the EduRAG open textbook chatbot proved effective using the aforementioned measure factors in producing responses that are grounded in relevant educational resources and attain a conversational high-quality response supporting faculty and students. The research team is conducting the IRA-approved user testing, including faculty and students across subject areas at Towson University. The user testing as a formal user study will help evaluate the performance of the EduRAG open textbook and   further validate these preliminary findings with a larger query set. 

\section{DISCUSSION, LIMITATIONS, AND FUTURE DIRECTIONS}
The development of EduRAG required the complex orchestration of vector search, semantic embeddings, and local LLM execution. Coordinating these components presented several technical challenges. Managing large models via the Ollama framework \cite{ollama2024} was particularly demanding, as modern LLMs consist of multi-gigabyte files requiring significant storage and computational resources. Continuous adaptation was also necessary to maintain compatibility with the rapid updates in AI libraries like LangChain \cite{langchain2023}.
A primary limitation of the current study is its reliance on local deployment, which, while beneficial for data privacy, requires careful resource management to avoid system bottlenecks during FAISS index tuning. Additionally, although the pilot study yielded promising results, future work will expand the evaluation to include a broader range of queries and incorporate human-in-the-loop feedback mechanisms.
To build on this foundation, future research will focus on several key areas:

\begin{itemize}
    \item Advanced Model Integration: Incorporating the latest models via OpenAI APIs to enhance reasoning and response quality.
    \item Scalability: Shifting from local hosting to cloud-based infrastructures like Amazon Web Services to improve real-time performance and multi-user support.
    \item Deep Indexing: Implementing full-text indexing of PDF documents beyond simple metadata to allow the chatbot to answer more granular questions about textbook content.
    \item Advanced Prompting: Employing few-shot and zero-shot prompting techniques to further refine the relevance of retrieved academic content.
    \item Cloud Migration: Shifting from local Ollama to cloud-based infrastructures like AWS to improve real-time performance.
\end{itemize}
By addressing these limitations, EduRAG, the open textbook chatbot, aims to further reduce the obstacles to obtaining high-quality instructional content, creating a more effective and interesting learning environment.

\section{conclusion}
This study presented EduRAG, a Retrieval-Augmented Generation (RAG)-based chatbot designed to improve the discovery and accessibility of open educational resources (OER), specifically open textbooks. By integrating semantic retrieval with large language model generation, the system enables users to interact with fragmented educational datasets through natural language queries and receive context-aware recommendations.
The experimental results demonstrate that the proposed approach effectively retrieves relevant resources while maintaining a low average latency of 7.85 seconds and a semantic score of 0.56. This proves that a locally hosted RAG architecture using Ollama and FAISS can match the performance of high-resource cloud systems while prioritizing data privacy and institutional cost-effectiveness.
The integration of vector-based retrieval and conversational AI shows the significant potential of hybrid AI systems to increase access to educational materials. By grounding the Llama 3.1 model in verified metadata from repositories like the Open Textbook Library, OASIS, and MERLOT, the project mitigates the hallucination risks associated with traditional LLMs. Overall, the proposed framework demonstrates that AI-driven conversational tools can support more efficient discovery of open textbooks for faculty and students and provide a robust foundation for future developments in intelligent, knowledge-grounded educational assistants.

\section*{Acknowledgment}
This work was supported by the School of Emerging Technologies (SET) at Towson University under a grant awarded for the Open Textbook Discovery Chatbot Project (Summer 2024–Summer 2026). The project represents a collaborative effort between Towson University and Brown University, involving faculty members and library professionals.

\bibliographystyle{IEEEtran}
\bibliography{chatbot_ref}
\FloatBarrier
\appendices
\section{User Interaction Queries and Chatbot Outputs}

\subsection{Prompt Template}

\begin{figure}[H]
% \begin{figure}[!t]
% \begin{figure}[!htbp]
\centering
\includegraphics[width=\columnwidth]{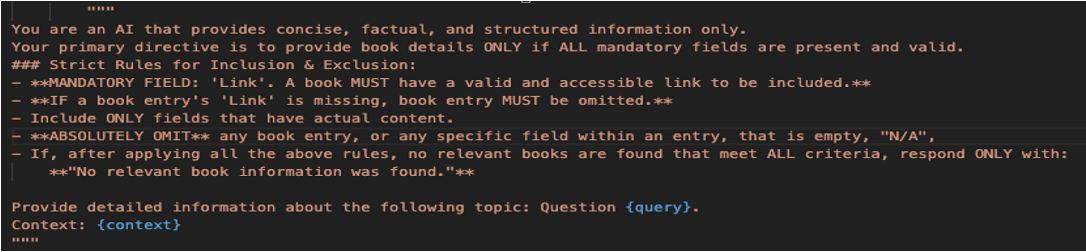}
\caption{Structured prompt template used for response generation.}
\label{fig:appendix_prompt}
\end{figure}

As shown in Fig.~\ref{fig:appendix_prompt}, a structured prompt template is used to guide the model in generating responses in a predefined and consistent format.

\subsection{Accounting Textbooks Query}
\begin{figure}[!t]
\centering
\includegraphics[width=\columnwidth, height=10.5cm, keepaspectratio]{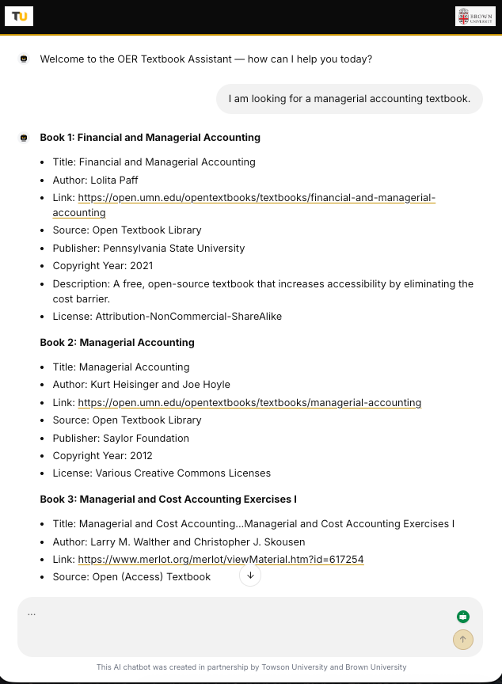}
\caption{Chatbot interaction for managerial accounting textbook query.}
\label{fig:appendix_accounting}
\end{figure}

As shown in Fig.~\ref{fig:appendix_accounting}, the EduRAG chatbot generates structured recommendations for managerial accounting textbooks, demonstrating its ability to retrieve relevant resources and present them with organized metadata in a clear and interpretable format.

% \begin{figure}[H]
% % \begin{figure}[!t]
% % \begin{figure}[!htbp]
% \centering
% \includegraphics[width=\columnwidth]{Picture1.png}
% \caption{Chatbot interaction for managerial accounting textbook query.}
% \label{fig:appendix_accounting}
% \end{figure}

\subsection{Psychology Textbooks Query}
\begin{figure}[!htbp]
\centering
\includegraphics[width=\columnwidth, height=10.5cm, keepaspectratio]{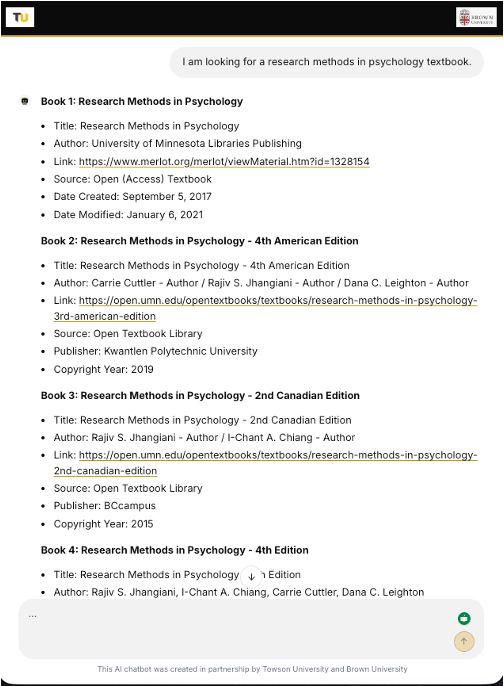}
\caption{Chatbot interaction for psychology textbook query.}
\label{fig:appendix_psychology}
\end{figure}

As shown in Fig.~\ref{fig:appendix_psychology}, the chatbot provides a list of psychology textbooks relevant to research methods in a structured and well-formatted manner.

% \begin{figure}[H]
% \begin{figure}[!t]

\end{document}